\documentclass[aps,pre,reprint,superscriptaddress,floatfix,amsmath,amssymb,nofootinbib]{revtex4-2}

\usepackage{graphicx}
\usepackage{bm}
\usepackage[colorlinks=true,linkcolor=blue,citecolor=blue,urlcolor=blue]{hyperref}
\usepackage[normalem]{ulem}
\usepackage{amsmath}

\newcommand{\ii}{\mathrm{i}}
\newcommand{\dd}{\,\mathrm{d}}

\begin{document}

\title{Anomalous Klein-type sub-barrier transmission in fractional quantum mechanics}

\author{R. T. Sibatov}
\email{ren_sib@bk.ru}
\affiliation{National Research University of Electronic Technology (MIET), Moscow, Russia}
\affiliation{Scientific-Manufacturing Complex ``Technological Centre'', Moscow, Russia}

\author{Z. Z. Alisultanov}
\email{zaur0102@gmail.com}
\affiliation{Moscow Institute of Physics and Technology, Institutskiy per. 9, Dolgoprudny 141701, Russia}
\affiliation{Amirkhanov Institute of Physics of Dagestan Federal Research Centre of RAS, Makhachkala, Russia}

\date{\today}

\begin{abstract}
Fractional quantum mechanics generalizes standard quantum theory to systems whose kinetic operator is a fractional Laplacian of order $0<\alpha<2$. This makes the Schr\"odinger equation spatially nonlocal and replaces the Wiener paths in the path integral with L\'evy motion trajectories. In this work, we show that fractional quantum dynamics gives rise to a Klein-type effect, in which the anomalous quantum transparency of potential barriers is caused by spatial nonlocality rather than by relativistic effects. The exact analytical solution for delta-function potentials indicates that, for $\alpha<2$, the transmission coefficient tends to a nonzero limit as the barrier strength grows without bound. For barriers of finite spatial extent, the effect is confirmed numerically using the Lippmann--Schwinger integral equation formalism and the Green's functions of the fractional equation. This reveals the specific features of quantum transparency for different values of the L\'evy index $\alpha$. In addition, the effect is independently confirmed within a lattice hopping model with power-law hopping integrals, which is a discrete realization of the fractional Schr\"odinger equation. We discuss the physical origins of the predicted effect and possible ways to realize it in quantum systems.
\end{abstract}

\maketitle

\section{Introduction}

The foundations of space-fractional quantum mechanics were laid by generalizing Feynman's path integral formulation \cite{Laskin2000}. While standard quantum theory relies on functional integration over continuous Brownian paths with Gaussian increment statistics, the fractional approach is built on L\'evy motion trajectories. The distribution of displacements in such processes is characterized by heavy power-law tails, and the key parameter of the theory is the L\'evy stability index $\alpha \in (0, 2]$.
This generalization of functional integration made it possible to derive the space-fractional Schr\"odinger equation and to lay the foundations of fractional statistical mechanics \cite{Laskin2000,Laskin2002}. In the generalized equation, the Laplace operator is replaced by the pseudodifferential fractional Riesz Laplacian $(-\hbar^2 \Delta)^{\alpha/2}$ (for an introduction to fractional derivatives and their physical applications see Ref.~\cite{Uchaikin2025, Uchaikin2013, carpinteri1997fractals, tarasov2013review}), and the Hamiltonian of a free particle takes the form
\[\hat{H}_0 = D_\alpha (-\hbar^2 \Delta)^{\alpha/2},\]
where $D_\alpha$ is a dimensional coefficient that replaces $1/(2m)$ and reduces to it at $\alpha = 2$. Accordingly, the free-particle dispersion law becomes a power law, $E(\mathbf{p}) = D_\alpha |\mathbf{p}|^\alpha$, which returns the standard parabolic dependence at $\alpha = 2$.
For $\alpha < 2$, the kinetic operator in the coordinate representation ceases to be a local differential operator and becomes an integral operator with a power-law kernel of the form $|x - x'|^{-(d+\alpha)}$ in a space of dimension $d$. The resulting spatial nonlocality substantially modifies the quantum dynamics, the structure of wave functions, and the nature of quantum transport. Of particular interest is the limiting case $\alpha \to 1$, in which the dispersion law becomes linear, $E(\mathbf{p}) \propto |\mathbf{p}|$. This brings the behavior of the system close to the kinematics of massless relativistic particles; however, the effect is achieved within a scalar wave equation, without resorting to the spinor formalism.

The similarity of the dispersion law at $\alpha = 1$ to the massless relativistic spectrum points to the possibility of realizing analogues of relativistic quantum effects in fractional systems, as well as their modification for other values of $\alpha < 2$. One of the most striking phenomena of this kind is the Klein paradox, the effect of anomalously high transparency of a high and wide potential barrier for relativistic particles. Within the framework of the conventional Dirac equation, this phenomenon is closely related to the existence of negative-energy states and the possibility of interband tunneling.
In this work, we consider a generalization of the Klein paradox within space-fractional quantum mechanics. In contrast to the standard relativistic picture, here the effect arises in a scalar nonrelativistic theory, and its essential condition is the spatial nonlocality of the kinetic operator and the presence of heavy power-law tails in wave transport.

Oskar Klein first arrived at this paradox in his seminal paper (1929)~\cite{Klein1929}, in which he examined the transmission of a relativistic particle through a potential barrier using the Dirac equation.
A systematic quantum-electrodynamic treatment, including the mechanism of particle-antiparticle pair production, is presented, for example, in the monograph \cite{Greiner}.
Direct observation of Klein tunneling for free elementary particles has not yet been achieved, as it would require ultra-strong electric fields (on the order of \(10^{16}~\text{V/cm}\)--the so-called Schwinger limit), which are unattainable in current laboratories for stationary barriers. However, this phenomenon has been successfully confirmed experimentally in condensed matter physics and analog quantum systems (such as ultracold atoms and trapped ions).
The experimental realization of Klein tunneling was first achieved in graphene, where linear Dirac dispersion and pseudospin chirality ensure perfect transparency of an electrostatic barrier at normal incidence. Katsnelson, Novoselov, and Geim \cite{Katsnelson2006} linked the Klein paradox to chirality conservation and proposed electrostatic p-n junctions as a platform. Young and Kim \cite{Young2009} first directly observed Klein tunneling in graphene heterojunctions via phase shifts in conductance interference under low magnetic fields, while Stander et al. \cite{Stander2009} quantitatively confirmed it in graphene p-n junctions, in agreement with a single chiral mode model. Perconte et al. \cite{Lee2017} later extended the effect to a high-temperature superconductor--graphene system, showing tunable Klein-like tunneling of Cooper pairs, and Lee et al. \cite{Lee2019} reported Klein tunneling at the SmB$_6$ topological insulator / YB$_6$ superconductor interface, evidenced by ideal Andreev reflection and conductance doubling. In acoustic analogs, Jiang et al. \cite{Jiang2020} directly observed Klein tunneling in phononic crystals with Dirac-like cones, and Zhu et al. \cite{Chen2023} confirmed a "super-Klein" regime for pseudospin $S=1$. 
Ultracold atoms provide an artificial, tunable platform for simulating Klein tunneling. Salger et al. \cite{Salger2011} observed anomalously high transparency of a barrier created by a far-off-resonance dipole laser and gravity for an $^{87}\text{Rb}$ condensate with effective Dirac dispersion in a bichromatic lattice, whose Dirac dynamics was theoretically described in \cite{Kling2012}.
Thus, Klein tunneling is now observed across electronic and wave systems, confirming its universal Dirac-like relativistic nature.

It is assumed that in fractional quantum mechanics, where the kinetic term is nonlocal, a high potential barrier that would normally strongly suppress tunneling may become anomalously transparent. This would occur because particles can be transferred across the barrier through nonlocal correlations, giving rise to resonant transmission regimes that depend on the fractional parameter and the shape of barrier. Such behaviour can be regarded as a fractional analogue of Klein tunneling, although it does not require relativistic effects or particle--antiparticle creation.
In Refs.~\cite{de2010fractional,de2011tunneling}, direct solution of the fractional Schr\"odinger equation gives a 
$\delta$-barrier transmission coefficient independent of barrier strength as 
$E\to0$, which may be interpreted as an indication of anomalous transparency of strong barriers. 

In treating quantum-mechanical problems within the fractional Schr\"odinger framework, one must take into account the nonlocality of equation. Conventional methods based on local differential equations, spatial partitioning, and local matching conditions cannot be applied in general case. A well-posed formulation should therefore specify the fractional operator, define the probability current, impose appropriate boundary or interface conditions, and verify the recovery of known results in the classical limit. Otherwise, a purely formal generalization of standard formulas may lead to conclusions that do not follow from the underlying equation. For a rectangular barrier, for example, plane-wave matching at the edges~\cite{Guo2006} ignores this nonlocality and generally does not yield solutions of the fractional Schr\"odinger equation, as indicated in \cite{Jeng2010}. Validation of the results by direct numerical simulations appropriate to the problem under consideration is therefore essential.

A natural lattice setting for examining these nonlocal effects is provided by the lattice counterpart of the fractional Schr\"odinger equation, namely a tight-binding chain with hopping integrals decaying as a power of distance, $J(r)\propto r^{-\mu}$~\cite{Stickler2013}. Such chains have been studied mainly in the context of localization, where long-range hopping produces power-law localized states and suppresses Anderson localization~\cite{Last1974,Rodriguez2000,Balagurov2004,Deng2018}, and more recently in connection with a semi-localized ground state~\cite{Bahovadinov2026}. Transmission through barriers and local defects in such systems has become topical also because they can now be realized experimentally with a tunable exponent, in trapped-ion chains~\cite{Richerme2014,Jurcevic2014} and Rydberg-atom arrays, where single-excitation hopping decays as a power law of distance, and in photonic systems emulating the fractional Schr\"odinger equation~\cite{Longhi2015,Zhang2015}. In these platforms a local detuning or defect acts as the barrier, and transport through it can be probed directly.

In this work, we investigate the penetrability of potential barriers in fractional quantum mechanics using analytical and numerical  approaches. First, using the integral representation, we rederive the known exact result for tunneling through a singular delta-function barrier and discuss why the transmission coefficient remains nonzero even in the limit of infinite barrier strength. Next, using the Lippmann--Schwinger integral equation together with the Green's function for the fractional Schr\"odinger equation, we numerically study the transmission of a particle through rectangular barriers of finite spatial width; this allows us to trace the continuous evolution of ``Klein-like'' transparency as a function of parameter $\alpha$. Finally, we verify the phenomenon at a microscopic level using a lattice-based hopping model characterized by a power-law jump distribution and weak diagonal disorder. This confirms the robustness of the effect and points to possible realizations in discrete quantum and optical systems.

\section{The Green's function method and delta barriers}

Let us consider the stationary scattering of a particle by a one-dimensional potential barrier within a model employing the fractional Riesz kinetic operator. Unlike the standard Schr\"odinger equation, this model accounts for nonlocal coupling between spatially separated regions, which alters transmission characteristics and necessitates an integral-based description of the scattering problem.
In units where $\hbar=1$, we consider the fractional-order stationary Schr\"odinger equation~\cite{Laskin2000, Guo2006, Stickler2013, de2010fractional, de2011tunneling}:
\begin{equation}
\left[D_\alpha(-\Delta)^{\alpha/2}+V(x)\right]
\psi(x)=E\psi(x),
\end{equation}
where $D_\alpha>0$, $E>0$, and $1<\alpha\leq2$.
The Riesz fractional Laplacian can be defined
via the Fourier transform:
\begin{equation}
\mathcal{F}\!\left[
(-\Delta)^{\alpha/2}\psi
\right](k)=|k|^\alpha\widehat{\psi}(k).
\end{equation}
For a free wave, the wave number and group velocity:
\begin{equation}
k_0=\left(\frac{E}{D_\alpha}\right)^{1/\alpha},
\qquad
v_0=\alpha D_\alpha k_0^{\alpha-1}.
\end{equation}

Let \(V(x)\) be a real potential vanishing as \(x \to \pm\infty\) and absolutely integrable on the whole real axis, i.e. \(V \in L^1(\mathbb{R})\).

For a wave incident from the left with unit amplitude,
the Lippmann--Schwinger equation in the coordinate representation has the form:
\begin{equation}
{
	\psi(x)=e^{\ii k_0x}
	+\int_{-\infty}^{\infty}
	G_\alpha^+(x-y;E)V(y)\psi(y)\dd y.
}
\label{eq:LS}
\end{equation}
The outgoing Green's function of the free operator \(D_\alpha|k|^\alpha\) has the form:
\begin{equation}\label{eq_green0}
G_\alpha^+(x;E)=
\frac{1}{2\pi}
\int_{-\infty}^{\infty}
\frac{e^{\ii kx}}
{E-D_\alpha|k|^\alpha+\ii0}\dd k.
\end{equation}

The leading term of the asymptotics of this function as \(|x|\to\infty\) is \(-\ii e^{\ii k_0|x|}/v_0\); the remainder decays. From the asymptotic behavior \(\psi(x)\to t e^{\ii k_0x}\) as \(x\to+\infty\) it follows
\begin{equation}
t=1-\frac{\ii}{v_0}
\int_{-\infty}^{\infty}
e^{-\ii k_0y}V(y)\psi(y)\dd y,
\qquad T=|t|^2.
\label{eq:t}
\end{equation}
The equality \(T=|t|^2\) holds because the free media on the left and on the right coincide. Thus, by solving equation \eqref{eq:LS} and substituting \(\psi(y)\) into \eqref{eq:t}, the transmission coefficient is calculated.

For \(V(x)=g\delta(x)\), where \(g>0\) is the barrier strength, equation \eqref{eq:t} takes the form
\begin{equation}
\psi(x)=e^{\ii k_0x}
+gG_\alpha^+(x;E)\psi(0),
\label{eq:psix}
\end{equation}
and the expression \eqref{eq:t} for the transmission coefficient
\begin{equation}
T = {\left| {1 - {{\ii g} \over {{v_0}}}\psi (0)} \right|^2}
\label{eq:t_delta}
\end{equation}
From \eqref{eq:psix}, after substituting \(x=0\), we find
\begin{equation}
\psi(0)=\frac{1}{1-gG_\alpha^+(0;E)}.\label{eq:psi0}
\end{equation}

Evaluating the Green's function \eqref{eq_green0} at the origin:
\begin{equation}\label{eq:green0}
G_0=G_\alpha^+(0;E)
=
\frac{1}{v_0}
\left[
\cot\left(\frac{\pi}{\alpha}\right)-\ii
\right].
\end{equation}
After substituting the obtained expression into \eqref{eq:psi0}, we find the transmission coefficient~\eqref{eq:t_delta}:
\begin{equation}\label{eq:teg}
{
	T(E,g)=
	\frac{[1-\gamma\cot(\pi/\alpha)]^2}
	{[1-\gamma\cot(\pi/\alpha)]^2+\gamma^2},
	\qquad
	\gamma=\frac{g}{\alpha D_\alpha k_0^{\alpha-1}}.
}
\end{equation}

As the strength of the delta barrier approaches infinity, the limiting value
\begin{equation}\label{eq:Tlimit}
{
	\lim_{g\to+\infty}T(E,g)
	=\cos^2\left(\frac{\pi}{\alpha}\right).
}
\end{equation}
In addition to confirming the findings of \cite{de2011tunneling}, this derivation provides an alternative framework for studying tunneling in fractional quantum mechanics and will be used in the next section to numerically determine the tunneling coefficient for barriers of finite width.

For $1<\alpha<2$, the limit \eqref{eq:Tlimit} is positive.
For $\alpha=2$, \eqref{eq:teg} gives the standard result:
\begin{equation}
T=\frac{1}{1+\left[g/(2D_2k_0)\right]^2},
\end{equation}
and tunneling probability vanishes as $g \to +\infty$

The non-zero limit of the transmission coefficient for $1 < \alpha < 2$ reflects the non-locality of kinetic operator: an infinitely strong point perturbation does not eliminate the interaction between half-axes. This limiting value is determined solely by the order $\alpha$ and is independent of energy. 

\begin{figure}[t]
	\centering
	\includegraphics[width=\columnwidth]{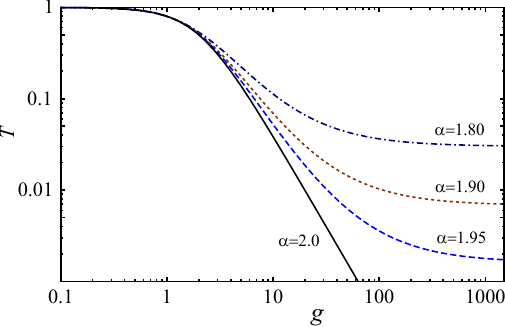}
	\caption{Dependence of the transmission coefficient on the delta-barrier strength $g$ for various values of $\alpha$.}
	\label{fig:barrier1}
\end{figure}

Consider two identical delta-function barriers
\begin{equation}
V(x)=g\delta(x+L/2)+g\delta(x-L/2),
\end{equation}
with $g>0$ and $L>0$.
Substituting this potential into the equation \eqref{eq:LS} yields
\begin{equation}
\begin{split}
\psi(x)={}&e^{\mathrm{i}k_0x}
+gG_\alpha^+(x+L/2;E)\psi(-L/2)\\
&+gG_\alpha^+(x-L/2;E)\psi(L/2).
\end{split}
\label{eq:psix2}
\end{equation}

Let's introduce notation.
\begin{equation}
\begin{aligned}
\psi_1&=\psi(-L/2), & \psi_2&=\psi(L/2),\\
G_0&=G_\alpha^+(0;E), & G_L&=G_\alpha^+(L;E).
\end{aligned}
\end{equation}
By successively setting $x=-L/2$ and $x=L/2$ in the expression \eqref{eq:psix2}
and taking into account the parity of the Green's function,
we obtain a system
\begin{equation}\label{eq:system_psi}
\begin{pmatrix}
1-gG_0 & -gG_L\\
-gG_L & 1-gG_0
\end{pmatrix}
\begin{pmatrix}
\psi_1\\
\psi_2
\end{pmatrix}
=
\begin{pmatrix}
e^{-\mathrm{i}k_0L/2}\\
e^{\mathrm{i}k_0L/2}
\end{pmatrix}.
\end{equation}

According to expression \eqref{eq:t}, the transmission amplitude for a given potential is determined by the expression
\begin{equation}\label{eq:tg_2delta}
t=1-\frac{\mathrm{i}g}{v_0}
\left(
e^{\mathrm{i}k_0L/2}\psi_1+
e^{-\mathrm{i}k_0L/2}\psi_2
\right).
\end{equation}
Solving the system \eqref{eq:system_psi} and substituting into \eqref{eq:tg_2delta}, we obtain
\begin{equation}\label{tg}
t=1-\frac{2\mathrm{i}g}{v_0}
\frac{1-gG_0+gG_L\cos(k_0L)}
{(1-gG_0)^2-g^2G_L^2}.
\end{equation}

\begin{figure*}[t]
	\centering
	\includegraphics[width=\textwidth]{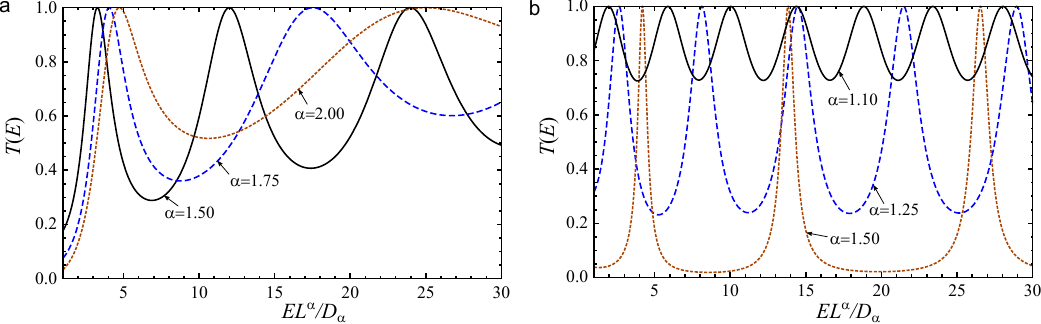}
\caption{Dependence of the transmission coefficient $T$ on energy for different values of $\alpha$ (indicated in the figure) and two values of the delta-barrier strength: $g=2$ (a) and $g=1000$ (b).}
	\label{fig:T_alpha_g}
\end{figure*}

The value of $G_0$ is determined by formula \eqref{eq:green0}, and $G_L$ is found according to the expression:
\begin{gather}
G_L=
-\frac{\mathrm{i}}{v_0}
e^{\mathrm{i}k_0L}-\frac{\sin(\pi\alpha/2)}{\pi}k_0^{1-\alpha}\nonumber\\
\times\int_0^\infty
\frac{
	z^\alpha e^{-k_0Lz}
}{
	1-2z^\alpha\cos(\pi\alpha/2)+z^{2\alpha}
}
\,\mathrm{d}z.
\end{gather}

Figure~\ref{fig:T_alpha_g} compares the dependences of the transmission coefficient \(T\) on energy for several values of \(\alpha\). Panels (a) and (b) correspond to \(g=2\) and \(g=1000\), which makes it possible to compare the behavior of \(T(E)\) for relatively weak and strong delta barriers.

Let us determine the minimum of the transmission coefficient for \(g\to\infty\) and \({k_0 L\gg1}\).
From expression \eqref{tg}, it follows that
\begin{equation}
\lim_{g\to\infty}t
=
1+\frac{2\mathrm{i}}{v_0}
\frac{
	G_0-G_L\cos(k_0L)
}{
	G_0^2-G_L^2
}.
\end{equation}
From this expression, under the assumption that \(k_0 L \gg 1\), the minimum value is attained at 
$$
\tan(k_0L)
=
-\frac{1}{\cot(\pi/\alpha)}.
$$
and determines the transmission coefficient
$$
T_{\min}
=
\frac{
	\cos^4\left(\frac{\pi}{\alpha}\right)
}{
	\left[
	1+\sin^2\left(\frac{\pi}{\alpha}\right)
	\right]^2
},
$$
The values obtained from this expression are consistent with the minima in Fig. \ref{fig:T_alpha_g}b.

For fractional quantum mechanics, the transfer-matrix method in its standard formulation is inapplicable, since it is based on local matching of solutions at the boundaries and on representing the wave function by plane waves between barriers, whereas the fractional Hamiltonian is nonlocal. The scattering matrix can in principle be defined, but it cannot be constructed by simply multiplying the local matrices of individual barriers. A correct calculation requires a global approach, for example the Lippmann--Schwinger equation.

\section{Numerical solution of the Lippmann--Schwinger equation}

Tunneling through a barrier of finite width was considered in \cite{Guo2006}. However, formula (41) obtained in \cite{Guo2006} for a rectangular barrier is correct only for \(\alpha=2\). In its derivation, the matching in \cite{Guo2006} uses quantities with the factor \((ik)^{\alpha-1}\), whereas for the image \(|p|^{\alpha}\) of the Riesz fractional Laplacian the natural quantity entering the current has the factor \(i k |k|^{\alpha-2}\); these expressions coincide only for \(\alpha=2\) (for \(k>0\), up to an inessential constant phase). Therefore, already the boundary conditions (35)--(38) do not correspond to the Schr\"odinger equation in the general fractional case. Moreover, for fractional \(\alpha\) the quantities \((ik)^{\alpha-1}\) are complex, \(S\) and \(R\) are complex, and \(T\) must be \(|S|^2\) rather than the square of an algebraic expression; the equality \(|R|^2+|S|^2=1\) does not follow automatically from (41). Finally, the fractional Laplacian is nonlocal, so the partition into the regions \(x<0\), \(0<x<a\), \(x>a\) and the local matching of plane waves at the points \(0\) and \(a\) constitute an approximation that is, in general, not exact. Therefore, (41) can be regarded as a formal generalization requiring additional justification or a replacement of the matching/current conditions.

The transition from the exactly solvable model of a singular potential to realistic barriers of finite extent in fractional differential quantum mechanics requires numerical methods. To this end, this section formulates a numerical procedure based on the Lippmann--Schwinger integral equation formalism and the Green's functions of the fractional equation, which makes it possible to quantitatively confirm the predicted Klein-type effect.
For a rectangular barrier of height \(V_0\) and width \(a\),
the integral in the Lippmann--Schwinger equation is restricted to the interval
\(D=(-a/2,a/2)\). We divide it into \(N\) equal parts
and choose the nodes at the midpoints:
\begin{equation}
h=\frac{a}{N},
\qquad
x_j=-\frac{a}{2}+\left(j-\frac12\right)h,
\qquad j=1,\ldots,N.
\end{equation}

Denoting \(\psi_j\approx\psi(x_j)\) and replacing the integral
by the midpoint rectangle quadrature formula, we obtain
a system of linear algebraic equations
\begin{equation}
\sum_{j=1}^{N}
\left[
\delta_{ij}
-
V_0hG_\alpha^+(x_i-x_j;E)
\right]\psi_j
=
e^{\mathrm{i}k_0x_i},
\label{eq:rectangular_discrete}
\end{equation}
where $i=1,\ldots,N$ and \(k_0=E^{1/\alpha}\).
Thus, the rectangular barrier is approximately replaced
by a set of point interactions with strength \(V_0h\).

The off-diagonal matrix elements are calculated using the previously
obtained representation of the Green's function, and the diagonal ones
using the exact formula \eqref{eq:green0} for \(G_\alpha^+(0;E)\).
For \(1<\alpha\leq2\), this value is finite.

After solving the system \eqref{eq:rectangular_discrete},
the transmission amplitude is found from the asymptotics of the wave
function to the right of the barrier. Since the group velocities
of the incident and transmitted waves coincide, the transmission coefficient
equals the squared modulus of this amplitude:
\begin{equation}
	T_N(\alpha)
	=
	\left|
	1-\frac{\mathrm{i}V_0h}{v_0}
	\sum_{j=1}^{N}
	e^{-\mathrm{i}k_0x_j}\psi_j
	\right|^2.
\end{equation}

The calculation is performed for selected values of \(\alpha\)
at fixed parameters \(E\), \(V_0\), and \(a\).
The convergence of the numerical solution is checked by successive
refinement of the grid. The criterion used is the condition
\begin{equation}
\left|T_{2N}(\alpha)-T_N(\alpha)\right|
<
\varepsilon.
\end{equation}

Let us denote the partition cells by
\begin{equation}
D_j=
\left(
-\frac{a}{2}+(j-1)h,\,
-\frac{a}{2}+jh
\right)
\end{equation}
and approximate the wave function by a constant value
\(\psi_j\) on each cell. Averaging the Lippmann--Schwinger equation over \(D_i\), we obtain
\begin{equation}
\sum_{j=1}^{N}
\left[
\delta_{ij}-V_0K_{ij}
\right]\psi_j
=
f_i,
\label{eq:rectangular_galerkin}
\end{equation}
where
\begin{equation}
K_{ij}
=
\frac{1}{h}
\int_{D_i}\int_{D_j}
G_\alpha^+(x-y;E)\,
\mathrm{d}y\,\mathrm{d}x
\end{equation}
and
\begin{equation}
f_i
=
\frac{1}{h}
\int_{D_i}e^{\mathrm{i}k_0x}\,\mathrm{d}x
=
s_h e^{\mathrm{i}k_0x_i},
\qquad
s_h=
\frac{\sin(k_0h/2)}{k_0h/2}.
\end{equation}
Thus, instead of point quadrature, the Galerkin method with piecewise-constant basis functions is used.

Since the Green's function depends only on the distance between points, the matrix \(K_{ij}\) is a symmetric, constant-diagonal matrix (a Toeplitz matrix):
\begin{equation}
K_{ij}=K_{ji}=\kappa_{|i-j|}.
\end{equation}
Therefore, it suffices to compute \(N\) distinct elements.

\begin{figure}[t]
	\centering
	\includegraphics[width=\columnwidth]{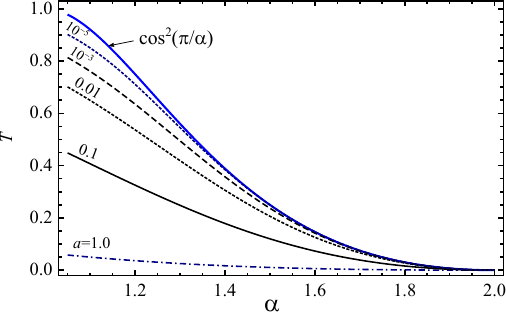}
	\caption{Dependence of the transmission coefficient on $\alpha$ for various barrier widths in the case $V_0 \gg E$. The curves are calculated by numerically solving the Lippmann--Schwinger equation. As the barrier width $a \to 0$, we observe that $T(\alpha) \to \cos^2(\pi/\alpha)$.}
	\label{fig:barrier2}
\end{figure}

For the resulting piecewise-constant approximation, the integrals that define the scattering amplitudes are calculated as follows:
\begin{equation}
\begin{split}
t_N&=1-\frac{\mathrm{i}V_0h s_h}{v_0}
\sum_{j=1}^{N}
e^{-\mathrm{i}k_0x_j}\psi_j,\\
r_N&=-\frac{\mathrm{i}V_0h s_h}{v_0}
\sum_{j=1}^{N}
e^{\mathrm{i}k_0x_j}\psi_j.
\end{split}
\end{equation}
Respectively,
\begin{equation}
T_N=|t_N|^2,
\qquad
R_N=|r_N|^2.
\end{equation}
As \(h\to0\), the factor \(s_h\to1\), and these expressions
reduce to point-quadrature formulas.

The calculation is performed on a sequence of grids--\(N\), \(2N\), and \(4N\)--with a check for the stability of the result. The precision used for integrating matrix elements and solving the linear system must be higher than the required precision for the transmission coefficient.

\begin{figure}[t]
	\centering
	\includegraphics[width=\columnwidth]{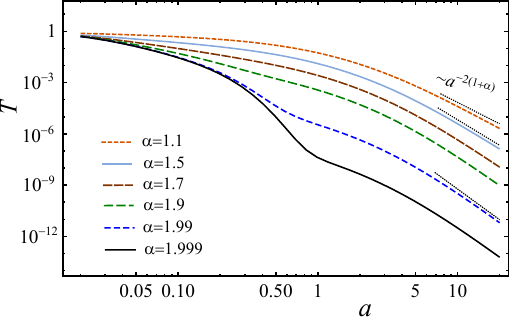}
	\caption{Dependence of the transmission coefficient on barrier width $a$ for various  values of $\alpha$ in the case $V_0 = 100 E$. The curves are calculated by numerically solving the Lippmann--Schwinger equation. The tails are compared with power-law functions $a^{-2(1+\alpha)}$ (dotted lines).}
	\label{fig:barrier3}
\end{figure}

Figure~\ref{fig:barrier2} shows the transmission coefficient for a rectangular barrier as a function of the parameter \(\alpha\) for several different barrier widths, in the regime where \(V_0 \gg E\). The curves were obtained by numerically solving the Lippmann-Schwinger equation. As the barrier width \(a\) approaches zero, the value \(T(\alpha)\) tends toward \(\cos^2(\pi/\alpha)\). This same limit corresponds to a delta-function barrier of infinite strength and is consistent with formula~\eqref{eq:Tlimit}. For finite barrier widths, the transmission probability remains non-zero even when \(V_0 \gg E\); the observed behavior can, in a certain sense, be considered an analogue of the Klein paradox within the framework of fractional quantum mechanics.

For \(1<\alpha<2\), the free Green function \eqref{eq_green0} admits the expansion
\begin{equation}
G_\alpha^+(x;E)
=
-\frac{\ii}{v_0}e^{\ii k_0|x|}
+
h_\alpha(x;E),
\label{eq:green-split}
\end{equation}
where \(H_\alpha\) is a real even function with power law tails:
\begin{equation}
	h_\alpha(x;E)
	\sim
	-\frac{
		D_\alpha\Gamma(\alpha+1)\sin(\pi\alpha/2)
	}{
		\pi E^2
	}|x|^{-1-\alpha},
\label{eq:H-tail}
\end{equation}

The free Green function itself does not describe subbarrier decay.
The suppression of transmission arises after solving the integral equation \eqref{eq:LS}, i.e., after taking into account multiple scattering on the entire barrier.
Nevertheless, substitution of the rectangular barrier into equation~\eqref{eq:LS}, together with accounting for the tails of the wave function, points to a possible power-law asymptotic behavior of the transmission coefficient with respect to the barrier width,
\(T\propto a^{-2(1+\alpha})\) as \(a\to\infty\),
which is confirmed by numerical calculation (Fig.~\ref{fig:barrier3}). As \(\alpha\to2\), the dependence becomes exponential.

\section{Tight-binding model with long-range hopping}

The natural lattice analogue of the continuum model based on the fractional differential Schr\"odinger equation is provided by discrete tight-binding systems with long-range power-law hopping \cite{Last1974, Rodrigez2000, Balagurov2004, Stickler2013}. In such models, nonlocal quantum walks arise directly from the structure of inter-site tunneling.

In the work of Last and Thouless \cite{Last1974}, a hypothesis was put forward about the existence, in three-dimensional disordered systems, of an intermediate regime with power-law localization of wave functions, separating the regions of extended states (at weak disorder) and exponentially localized states (at strong disorder). The notion of universal exponential localization of all states in one-dimensional systems with uncorrelated disorder breaks down when long-range power-law hopping is introduced~\cite{Rodrigez2000}. The resulting nonparabolic (nonanalytic) dispersion law suppresses Anderson localization, which goes beyond the standard one-parameter scaling theory.

In the work of Balagurov et al. \cite{Balagurov2004}, a tight-binding model with random diagonal energies and deterministic long-range hopping decaying as a power law with the distance between sites was studied. The original Hamiltonian has the form
\begin{equation}
H=\sum_{\mathbf i}\varepsilon_{\mathbf i}|\mathbf i\rangle\langle\mathbf i|
+\sum_{\mathbf i \neq \mathbf j}J_{\mathbf i\mathbf j}|\mathbf i\rangle\langle\mathbf j|,
\qquad
J_{\mathbf i\mathbf j}=\frac{J}{|\mathbf i-\mathbf j|^{\mu}},
\label{eq:1}
\end{equation}
where $\varepsilon_{\mathbf i}$ are uncorrelated random variables, and the energy is measured in units of the nearest-neighbor hopping integral ($J=1$). In the absence of disorder, the eigenstates are plane waves, and near the upper band edge the dispersion law has a power-law form:
\begin{equation}
E_{\mathbf k}=E_0-A_d(\mu)|\mathbf k|^{\mu-d}
-B_d(\mu)|\mathbf k|^2+O(|\mathbf k|^4).
\label{eq:3}
\end{equation}
Expression \eqref{eq:3} demonstrates the connection of the system under consideration with power-law localization problems: for $\mu < d+2$, the leading nonanalytic contribution $|\mathbf k|^{\mu-d}$ dominates over the standard quadratic term $|\mathbf k|^2$.
To calculate the averaged propagator, the authors use the coherent potential approximation. It is shown that in the regime $d < \mu < 3d/2$ the phase coherence length diverges at the upper band edge for arbitrarily strong disorder. For $\mu > 3d/2$, this length remains finite at fixed disorder and diverges only when the disorder strength tends to zero or when the band edge is approached. The results of numerical simulations for a one-dimensional chain are in good agreement with the analytical estimates~\cite{Balagurov2004}.

In the work of Deng et al. \cite{Deng2018}, a one-dimensional model with long-range power-law hopping of the form $1/r^\mu$ between particles whose coordinates are distributed according to a Poisson law is studied. Spatial fluctuations of the particle positions give rise to effective diagonal and off-diagonal disorder. The authors show that almost all eigenstates (except for a narrow region near the ground state) remain localized for any $\mu > 0$, and the wave-function profile decays as a power law rather than exponentially.
The key result of the work is the establishment of a duality of the power-law localization exponent: $\gamma(\mu) = \gamma(2-\mu)$ for $0 < \mu < 1$. This means that systems with super-long-range ($\mu < 1$) and rapidly decaying ($\mu > 1$) hopping exhibit the same asymptotics of wave-function decay. The discovered duality defines a new class of systems with power-law localization. It is also shown that this symmetry is broken when random signs are introduced into the hopping matrix elements, but is preserved under their regular alternating (staggered) modulation \cite{Deng2018}.

Stickler \cite{Stickler2013}, considering the fractional Schr\"odinger equation, discretized the fractional-order Laplacian on a regular lattice using the Gr\"unwald--Letnikov finite-difference operator and arrived at the concept of a ``L\'evy crystal'', a one-dimensional tight-binding model with long-range power-law hopping integrals. The appendix discusses the direct relation between the tight-binding model with power-law hopping and fractional-differential quantum mechanics.

In a recent work \cite{Bahovadinov2026}, the ground state of a one-dimensional model with hopping decaying according to the power law \(t(r)=J_0/r^\mu\) was studied in the presence of diagonal disorder. For weak disorder, the authors found that in the long-wavelength limit the dispersion law remains a power law, that is, disorder does not change its form but only weakly mixes the momentum modes. In the momentum representation near the band edge, a singular dispersion relation was obtained:
\begin{equation}
E_k-E_0=C_\mu|k|^{\mu-1}+B_\mu k^2+O(k^4),
\end{equation}
where $C_\mu=-\Gamma(1-\mu)\sin(\pi\mu/2)>0$.
It was shown that the ground state in momentum space is semi-localized: it has a finite condensate at \(k=0\) and power-law tails \(|\psi(k)|^2\sim|k|^{-2(\mu-1)}\), and the generalized fractal dimensions were determined.

\begin{figure*}[t]
	\centering
	\includegraphics[width=\textwidth]{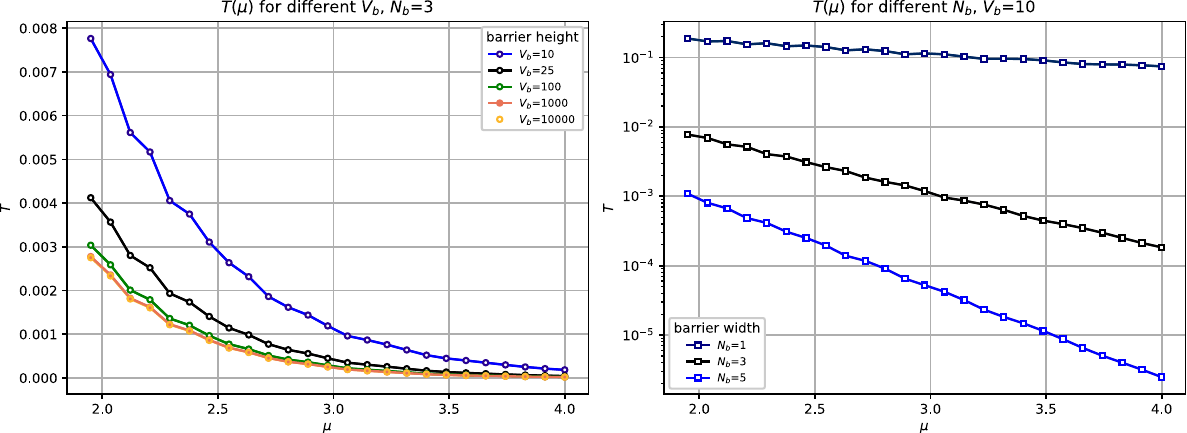}
	\caption{Dependence of the transmission coefficient $T$ on the exponent $\mu$ in the hopping integral $J(r)=J_0/|r|^{\mu}$, calculated using the Fisher--Lee formula for $E=0.25$, barrier site counts $L_b=1$ and $L_b=3$, a barrier height $V_b=25.00$, and weak disorder $W=0.01$.}
	\label{fig:trans_TB}
\end{figure*}

In this work, we use a tight-binding model with power-law hopping integrals to confirm the effect of anomalous Klein-type sub-barrier transmission in fractional quantum mechanics.
The transmission coefficient was calculated using the formula
\[T(E,\mu)=\Gamma_L\Gamma_R\,|G^{r}_{0,N-1}(E,\mu)|^{2},\]
which relates the transmission coefficient to the off-diagonal element of the retarded Green's function of a finite scattering region. The scattering region was a one-dimensional chain of $N=300$ sites and was described by the Hamiltonian
\[H=\sum_{i}\varepsilon_i|i\rangle\langle i|
+\sum_{i\neq j}J_0|i-j|^{-\mu}|i\rangle\langle j|\]
with hopping integrals $J(r)=J_0/|r|^{\mu}$ ($J_0=1.00$) and on-site energies $\varepsilon_i=\varepsilon_i^{(0)}+V_b\,\delta_{i\in\text{b}}$, where $\varepsilon_i^{(0)}\in\mathcal{U}[-\tfrac{W}{2},\tfrac{W}{2}]$ model weak disorder with $W=0.01$, and a barrier of width $L_b$ and height $V_b$ occupied the $L_b$ central sites. Semi-infinite one-dimensional leads with hopping $t_{\text{lead}}=1.00$, matched to $J(1)=J_0$, were attached to the ends of the scattering region. Their contribution was taken into account through the surface self-energies $\Sigma_{L,R}(E)$, calculated analytically; the corresponding broadenings $\Gamma_{L,R}=-2\,\mathrm{Im}\,\Sigma_{L,R}$ ensure the normalization $T\in[0,1]$ ($T\equiv1$ for an ideal ballistic conductor).

Note that the calculated transmission coefficient $T(E)$ characterizes transport through the entire $N$-site scattering region, which includes the barrier $L_b$ at its center, rather than the transparency of the barrier alone. At small $\mu$, the contribution of long-range hops that shunt the barrier (including the direct transition $0\to N-1$) is comparable to the tunneling contribution, whereas in the limit $\mu\to\infty$ the quantity $T(E)$ turns into the transmission coefficient through an isolated barrier. As a correction, the barrier transmission coefficient was calculated as the difference between the corresponding coefficients for the lattice with and without the barrier (the plots show the corrected coefficient).

The Green's function $G^{r}(E)=[(E+i\eta)I-H-\Sigma_L-\Sigma_R]^{-1}$ was found by inverting a dense $N\times N$ matrix with a small imaginary addition $\eta=10^{-9}$. For each value of $\mu$, the transmission coefficient was calculated at a fixed energy of the incident electron $E=0.25$ (in units of $J_0$), which lies inside the band $[-2t_{\text{lead}},\,2t_{\text{lead}}]$ of the leads and well below the top of the barrier $V_b$, and the result was averaged over $n_{\text{dis}}=20$ independent realizations of the diagonal disorder. The plot shows the mean value $T(\alpha)$ (see Fig. \ref{fig:trans_TB}).

\section{DISCUSSION AND POSSIBLE REALIZATIONS} 
	
In the standard formulation, the Klein paradox refers to the tunneling of a relativistic particle through a high potential barrier. Unlike the relativistic mechanisms, the effect considered here arises within the nonrelativistic equation of fractional quantum mechanics, owing to the nonlocal nature of the fractional kinetic-energy operator.

The effect can be probed in systems with tunable nonlocal kinetics, with two signatures: (i) saturation of the transmission coefficient as the barrier strength increases, and (ii) a power-law rather than exponential decay of the transmission with barrier width.

In photonic systems the fractional Schr\"odinger equation can be emulated by an optical cavity with phase masks~\cite{Longhi2015,Zhang2015}, with a narrow region of modified refractive index playing the role of the barrier. Propagation of beams through barrier potentials in this setting, including the control of transmission and reflection by the barrier depth, has been considered in Refs.~\cite{Huang2017,ZhangZener2017}, which makes the comparison of the transmission with the predictions of Secs.~II and III directly possible. In quantum simulators with tunable power-law couplings, such as trapped-ion chains~\cite{Richerme2014,Jurcevic2014} and Rydberg arrays~\cite{Defenu2023}, the single-excitation sector is the hopping model considered in Sec.~IV with $\mu$ controlled by the setup, and a site detuned by $V_b$ plays the role of the barrier; the regime $1<\alpha<2$ corresponds to $2<\mu<3$. Dipolar coupling ($\mu=3$) corresponds to the marginal case $\alpha=2$, where $T_\infty$ vanishes in the continuum limit. An energy dependence measured at fixed $V_b$ (Fig.~2) tests the equivalence of the limits $g\to\infty$ and $E\to0$, and a series of $L_b$ tests Eq.~\eqref{eq:Tlimit}.

Fractional-power spectra also arise as an effective description of many-particle systems with nonlocal interparticle interaction, for example a degenerate electron gas~\cite{Alisultanov1,Alisultanov2}, which may be relevant for solid-state realizations; a quantitative relation between the microscopic parameters and the effective L\'evy index remains an open question.

Several limitations should be noted. The results refer to the one-dimensional stationary problem; in higher dimensions the saturation value will depend on the angle of incidence and on the geometry of the barrier. Finite temperature, decoherence and disorder smear the resonances in Fig.~2 and can mask the saturation at very small transmission.

\section{Conclusion}

This work studies barrier penetration in fractional quantum mechanics, where the standard kinetic operator is replaced by a fractional Laplacian of order $0 < \alpha < 2$. The resulting Schr\"odinger equation is spatially nonlocal, and the Wiener paths of the standard path integral formulation give way to L\'evy-type trajectories.

Conventional approaches must be applied with caution in the fractional setting: the usual local matching conditions and probability-current expressions cannot be transferred automatically. The problem must be formulated consistently and its classical limit verified; otherwise, a formal generalization may not follow from the underlying equation. Where possible, solutions and effects should be confirmed by simulations.

We show that the spatial nonlocality inherent in fractional quantum dynamics can produce a Klein-like effect. Unlike the relativistic Klein paradox, this anomalous transparency of a potential barrier is nonrelativistic in origin and follows from the structure of the fractional kinetic operator. Using an exact analytical solution of Lippmann--Schwinger integral equation for a singular delta-function potentials, we show that for $\alpha < 2$ the transmission coefficient tends to a nonzero limit as the barrier strength grows without bound. 
For barriers of finite spatial extent, this predicted effect is confirmed numerically. The calculations are performed using the Lippmann--Schwinger integral equation with  Green's functions for the fractional Schr\"odinger equation. This approach allows for the direct incorporation of the nonlocality inherent in the fractional Laplacian, avoiding the need to reduce the problem to local matching of wave functions at the barrier boundaries. Numerical analysis has made it possible to track how the transmission coefficient depends on the height and width of the barrier, as well as to characterize the specific nature of quantum transparency for various values of the L\'evy index $\alpha$.

Independent confirmation of this effect has been obtained using a lattice-based hopping model with power-law hopping integrals. This model serves as a discrete realization of the fractional Schr\"odinger equation, demonstrating that anomalous transparency persists not only in the continuum description but also in systems featuring long-range quantum transitions on a lattice. Thus, the emergence of this effect is rooted in the general mechanism of long-range hopping, rather than being an artifact of any specific mathematical solution method.
The combination of analytical and numerical solutions to the Schr\"odinger equation, along with the lattice-based results, indicates that fractional quantum nonlocality fundamentally alters the conventional picture of tunneling.

These findings suggest that anomalous Klein-type sub-barrier transmission could be observed experimentally in systems with long-range hopping, including artificial quantum lattices, systems with tunable long-range couplings, and other platforms whose effective kinetics are described by the fractional Laplacian.

\section*{Acknowledgments} ZZA thanks the Ministry of Science and Higher Education of the Russian Federation (Goszadaniye) (No. FSMG-2026-0012).

\bibliographystyle{apsrev4-2}
\bibliography{refss}

@article{Laskin2000,
  author  = {Laskin, Nick},
  title   = {Fractional quantum mechanics},
  journal = {Phys. Rev. E},
  volume  = {62},
  number  = {3},
  pages   = {3135--3145},
  year    = {2000},
  doi     = {10.1103/PhysRevE.62.3135}
}

@article{Laskin2002,
  author  = {Laskin, Nick},
  title   = {Fractional {Schr\"odinger} equation},
  journal = {Phys. Rev. E},
  volume  = {66},
  number  = {5},
  pages   = {056108},
  year    = {2002},
  doi     = {10.1103/PhysRevE.66.056108}
}

@article{Klein1929,
  author  = {Klein, Oskar},
  title   = {Die {R}eflexion von {E}lektronen an einem {P}otentialsprung nach der relativistischen {D}ynamik von {D}irac},
  journal = {Z. Phys.},
  volume  = {53},
  pages   = {157--165},
  year    = {1929},
  doi     = {10.1007/BF01339716}
}

@book{Greiner,
  author    = {Greiner, Walter and M{\"u}ller, Berndt and Rafelski, Johann},
  title     = {Quantum Electrodynamics of Strong Fields},
  publisher = {Springer},
  address   = {Berlin, Heidelberg},
  year      = {1985}
}

@article{Katsnelson2006,
  author  = {Katsnelson, M. I. and Novoselov, K. S. and Geim, A. K.},
  title   = {Chiral tunnelling and the {Klein} paradox in graphene},
  journal = {Nat. Phys.},
  volume  = {2},
  pages   = {620--625},
  year    = {2006},
  doi     = {10.1038/nphys384}
}

@book{carpinteri1997fractals,
	editor    = {Carpinteri, Alberto and Mainardi, Francesco},
	title     = {Fractals and Fractional Calculus in Continuum Mechanics},
	series    = {CISM Courses and Lectures},
	volume    = {378},
	publisher = {Springer},
	address   = {Vienna},
	year      = {1997},
	doi       = {10.1007/978-3-7091-2664-6}
}

@article{tarasov2013review,
	author  = {Tarasov, Vasiliy E.},
	title   = {Review of some promising fractional physical models},
	journal = {Int. J. of Mod. Phys. B},
	volume  = {27},
	number  = {09},
	pages   = {1330005},
	year    = {2013},
	doi     = {10.1142/S0217979213300053}
}

@article{Young2009,
  author  = {Young, Andrea F. and Kim, Philip},
  title   = {Quantum interference and {Klein} tunnelling in graphene heterojunctions},
  journal = {Nat. Phys.},
  volume  = {5},
  pages   = {222--226},
  year    = {2009},
  doi     = {10.1038/nphys1198}
}

@article{Stander2009,
  author  = {Stander, N. and Huard, B. and Goldhaber-Gordon, D.},
  title   = {Evidence for {Klein} tunneling in graphene p-n junctions},
  journal = {Phys. Rev. Lett.},
  volume  = {102},
  pages   = {026807},
  year    = {2009},
  doi     = {10.1103/PhysRevLett.102.026807},
  eprint  = {0806.2319},
  archivePrefix = {arXiv}
}

@article{Lee2017,
  author  = {Perconte, David and Cuellar, Fabian A. and Moreau-Luchaire, Constance and Piquemal-Banci, Maelis and Galceran, Regina and Kidambi, Piran R. and Martin, Marie-Blandine and Hofmann, Stephan and Bernard, Rozenn and Dlubak, Bruno and Seneor, Pierre and Villegas, Javier E.},
  title   = {Tunable {Klein}-like tunnelling of high-temperature superconducting pairs into graphene},
  journal = {Nat. Phys.},
  volume  = {14},
  pages   = {25--29},
  year    = {2018},
  doi     = {10.1038/nphys4278}
}

@article{Lee2019,
  author  = {Lee, Seunghun and Stanev, Valentin and Zhang, Xiaohang and Stasak, Drew and Flowers, Jack and Higgins, Joshua S. and Dai, Sheng and Blum, Thomas and Pan, Xiaoqing and Yakovenko, Victor M. and Paglione, Johnpierre and Greene, Richard L. and Galitski, Victor and Takeuchi, Ichiro},
  title   = {Perfect {Andreev} reflection due to the {Klein} paradox in a topological superconducting state},
  journal = {Nature},
  volume  = {570},
  pages   = {344--348},
  year    = {2019},
  doi     = {10.1038/s41586-019-1305-1},
  eprint  = {1806.09765},
  archivePrefix = {arXiv}
}

@article{Jiang2020,
  author  = {Jiang, Xue and Shi, Chengzhi and Li, Zhenglu and Wang, Siqi and Wang, Yuan and Yang, Sui and Louie, Steven G. and Zhang, Xiang},
  title   = {Direct observation of {Klein} tunneling in phononic crystals},
  journal = {Science},
  volume  = {370},
  number  = {6523},
  pages   = {1447--1450},
  year    = {2020},
  doi     = {10.1126/science.abe2011}
}

@article{Chen2023,
  author  = {Zhu, Yifan and Merkel, Aur{\'e}lien and Cao, Liyun and Zeng, Yi and Wan, Sheng and Guo, Tong and Su, Zihao and Gao, Siyuan and Zeng, Haohan and Zhang, Hui and Assouar, Badreddine},
  title   = {Experimental observation of super-{Klein} tunneling in phononic crystals},
  journal = {Appl. Phys. Lett.},
  volume  = {122},
  pages   = {211701},
  year    = {2023},
  doi     = {10.1063/5.0151336}
}

@article{Salger2011,
  author  = {Salger, Tobias and Grossert, Christopher and Kling, Sebastian and Weitz, Martin},
  title   = {Klein tunneling of a quasirelativistic {Bose-Einstein} condensate in an optical lattice},
  journal = {Phys. Rev. Lett.},
  volume  = {107},
  pages   = {240401},
  year    = {2011},
  doi     = {10.1103/PhysRevLett.107.240401},
  eprint  = {1108.4447},
  archivePrefix = {arXiv}
}

@article{Kling2012,
  author  = {Witthaut, D. and Salger, T. and Kling, S. and Grossert, C. and Weitz, M.},
  title   = {On the effective {Dirac} dynamics of ultracold atoms in bichromatic optical lattices},
  journal = {Phys. Rev. A},
  volume  = {84},
  pages   = {033601},
  year    = {2011},
  doi     = {10.1103/PhysRevA.84.033601},
  eprint  = {1102.4047},
  archivePrefix = {arXiv}
}

@article{Guo2006,
  author  = {Guo, Xiaoyi and Xu, Mingyu},
  title   = {Some physical applications of fractional {Schr\"odinger} equation},
  journal = {J. Math. Phys.},
  volume  = {47},
  number  = {8},
  pages   = {082104},
  year    = {2006}
}

@article{Stickler2013,
  author  = {Stickler, Benjamin A.},
  title   = {Potential condensed-matter realization of space-fractional quantum mechanics: The one-dimensional {L\'evy} crystal},
  journal = {Phys. Rev. E},
  volume  = {88},
  number  = {1},
  pages   = {012120},
  year    = {2013},
  doi     = {10.1103/PhysRevE.88.012120}
}

@article{de2010fractional,
  author  = {de Oliveira, E. Capelas and Costa, Felix Silva and Vaz, Jr., Jayme},
  title   = {The fractional {Schr\"odinger} equation for delta potentials},
  journal = {J. Math. Phys.},
  volume  = {51},
  pages   = {123517},
  year    = {2010},
  doi     = {10.1063/1.3525976}
}

@article{de2011tunneling,
  author  = {de Oliveira, E. Capelas and Vaz, Jr., Jayme},
  title   = {Tunneling in fractional quantum mechanics},
  journal = {J. Phys. A: Math. Theor.},
  volume  = {44},
  number  = {18},
  pages   = {185303},
  year    = {2011},
  doi     = {10.1088/1751-8113/44/18/185303},
  eprint  = {1011.1948},
  archivePrefix = {arXiv}
}

@book{Uchaikin2025,
  author    = {Uchaikin, Vladimir V.},
  title     = {Fractional Derivatives for Physicists and Engineers: Volume {II}, Applications},
  publisher = {Springer Nature Singapore},
  year      = {2025}
}

@book{Uchaikin2013,
	author    = {Uchaikin, Vladimir V. and Sibatov, Renat T.},
	title     = {Fractional Kinetics in Solids},
	publisher = {World Scientific},
	year      = {2013},
	doi       = {10.1142/8185}
}

@article{Last1974,
  author  = {Last, B. J. and Thouless, D. J.},
  title   = {Evidence for power law localization in disordered systems},
  journal = {J. Phys. C: Solid State Phys.},
  volume  = {7},
  number  = {4},
  pages   = {699--715},
  year    = {1974}
}

@article{Rodrigez2000,
  author  = {Rodr{\'\i}guez, A. and Malyshev, V. A. and Dom{\'\i}nguez-Adame, F.},
  title   = {Quantum diffusion and lack of universal one-parameter scaling in one-dimensional disordered lattices with long-range coupling},
  journal = {J. Phys. A: Math. Gen.},
  volume  = {33},
  number  = {15},
  pages   = {L161--L166},
  year    = {2000}
}

@article{Balagurov2004,
  author  = {Balagurov, D. B. and Malyshev, V. A. and Dom{\'\i}nguez-Adame, F.},
  title   = {Phase coherence in tight-binding models with nonrandom long-range hopping},
  journal = {Phys. Rev. B},
  volume  = {69},
  number  = {10},
  pages   = {104204},
  year    = {2004},
  doi     = {10.1103/PhysRevB.69.104204}
}

@article{Deng2018,
  author  = {Deng, X. and Kravtsov, V. E. and Shlyapnikov, G. V. and Santos, L.},
  title   = {Duality in power-law localization in disordered one-dimensional systems},
  journal = {Phys. Rev. Lett.},
  volume  = {120},
  number  = {11},
  pages   = {110602},
  year    = {2018},
  doi     = {10.1103/PhysRevLett.120.110602},
  eprint  = {1706.04088},
  archivePrefix = {arXiv}
}

@misc{Bahovadinov2026,
  author  = {Bahovadinov, Murod S. and Jalolov, Faridun N. and Kravtsov, Vladimir E. and Altshuler, Boris L. and Shlyapnikov, Georgy V.},
  title   = {Semi-localized ground state in a 1D system with long-range hopping},
  year    = {2026},
  eprint  = {2608.25806},
  archivePrefix = {arXiv}
}

@article{Alisultanov1,
  author  = {Alisultanov, Z. Z. and Meilanov, R. P.},
  title   = {Some problems of the theory of quantum statistical systems with an energy spectrum of the fractional-power type},
  journal = {Theor. Math. Phys.},
  volume  = {173},
  number  = {1},
  pages   = {1445--1456},
  year    = {2012}
}

@article{Alisultanov2,
  author  = {Alisultanov, Z. Z. and Meilanov, R. P.},
  title   = {Some features of quantum statistical systems with an energy spectrum of the fractional-power type},
  journal = {Theor. Math. Phys.},
  volume  = {171},
  number  = {3},
  pages   = {769--779},
  year    = {2012}
}

@article{Jeng2010,
  author  = {Jeng, M. and Xu, S.-L.-Y. and Hawkins, E. and Schwarz, J. M.},
  title   = {On the nonlocality of the fractional {Schr\"odinger} equation},
  journal = {J. Math. Phys.},
  volume  = {51},
  pages   = {062102},
  year    = {2010}
}

@article{Longhi2015,
  author  = {Longhi, Stefano},
  title   = {Fractional {Schr\"odinger} equation in optics},
  journal = {Opt. Lett.},
  volume  = {40},
  pages   = {1117},
  year    = {2015}
}

@article{Zhang2015,
  author  = {Zhang, Yiqi and Liu, Xing and Beli{\'c}, Milivoj R. and Zhong, Weiping and Zhang, Yanpeng and Xiao, Min},
  title   = {Propagation dynamics of a light beam in a fractional {S}chr{\"o}dinger equation},
  journal = {Phys. Rev. Lett.},
  volume  = {115},
  pages   = {180403},
  year    = {2015},
  doi     = {10.1103/PhysRevLett.115.180403}
}

@article{Huang2017,
  author  = {Huang, Changming and Dong, Liangwei},
  title   = {Beam propagation management in a fractional {S}chr{\"o}dinger equation},
  journal = {Sci. Rep.},
  volume  = {7},
  pages   = {5442},
  year    = {2017},
  doi     = {10.1038/s41598-017-05926-5}
}

@article{ZhangZener2017,
  author  = {Zhang, Yiqi and Wang, Rong and Zhong, Hua and Zhang, Jingfeng and Beli{\'c}, Milivoj R. and Zhang, Yanpeng},
  title   = {Optical {B}loch oscillation and {Z}ener tunneling in the fractional {S}chr{\"o}dinger equation},
  journal = {Sci. Rep.},
  volume  = {7},
  pages   = {17872},
  year    = {2017},
  doi     = {10.1038/s41598-017-17995-7}
}

@article{Richerme2014,
  author  = {Richerme, P. and Gong, Z.-X. and Lee, A. and Senko, C. and Smith, J. and Foss-Feig, M. and Michalakis, S. and Gorshkov, A. V. and Monroe, C.},
  title   = {Non-local propagation of correlations in quantum systems with long-range interactions},
  journal = {Nature},
  volume  = {511},
  pages   = {198},
  year    = {2014}
}

@article{Jurcevic2014,
  author  = {Jurcevic, P. and Lanyon, B. P. and Hauke, P. and Hempel, C. and Zoller, P. and Blatt, R. and Roos, C. F.},
  title   = {Quasiparticle engineering and entanglement propagation in a quantum many-body system},
  journal = {Nature},
  volume  = {511},
  pages   = {202},
  year    = {2014}
}

@article{Rodriguez2000,
  author  = {Rodr{\'\i}guez, A. and Malyshev, V. A. and Dom{\'\i}nguez-Adame, F.},
  title   = {Quantum diffusion and lack of universal one-parameter scaling in one-dimensional disordered lattices with long-range coupling},
  journal = {J. Phys. A: Math. Gen.},
  volume  = {33},
  pages   = {L161},
  year    = {2000}
}

@article{Defenu2023,
  author  = {Defenu, N. and Donner, T. and Macr{\`\i}, T. and Pagano, G. and Ruffo, S. and Trombettoni, A.},
  title   = {Long-range interacting quantum systems},
  journal = {Rev. Mod. Phys.},
  volume  = {95},
  pages   = {035002},
  year    = {2023}
}

\end{document}